\documentclass[letterpaper]{article}
\usepackage{aaai2027}
\nocopyright
\usepackage[hyphens]{url}
\usepackage{graphicx}
\usepackage{natbib}
\usepackage{caption}
\usepackage{amsmath,amssymb}
\usepackage{booktabs}
\usepackage{colortbl}
\definecolor{royalblue}{RGB}{35,78,154}
\definecolor{tableStripe}{RGB}{243,246,252}
\definecolor{tableHighlight}{RGB}{229,236,249}
\definecolor{tableRule}{RGB}{92,99,112}
\newcommand{\compacttablestyle}{%
  \small
  \renewcommand{\arraystretch}{0.88}%
  \setlength{\aboverulesep}{0.35ex}%
  \setlength{\belowrulesep}{0.35ex}%
  \arrayrulecolor{tableRule}%
}
\newcommand{\figref}[1]{\textcolor{royalblue}{Figure~\ref{#1}}}
\newcommand{\tabref}[1]{\textcolor{royalblue}{Table~\ref{#1}}}

\title{PhoST-Field: Self-Supervised Continuous 4D Fluorescence Denoising\\
under Nonstationary Photon Statistics}
\author{
  Cunmin Zhao\textsuperscript{\rm 1},
  Zelin Li\textsuperscript{\rm 2}\corresponding
}
\affiliations{
  \textsuperscript{\rm 1}Department of Biology, Hong Kong Baptist University, Hong Kong (SAR China)\\
  \textsuperscript{\rm 2}Department of Electrical Engineering, City University of Hong Kong, Hong Kong (SAR China)\\
  zhaocunmin@gmail.com, zelinli6-c@my.cityu.edu.hk
}

\begin{document}
\let\plaincite\cite
\renewcommand{\cite}[1]{\textcolor{royalblue}{\plaincite{#1}}}
\raggedbottom
\maketitle

\begin{abstract}
Sequentially scanned, photon-limited 3D+t fluorescence microscopy combines asynchronous slice acquisition, nonstationary Poisson--Gaussian noise, cumulative photobleaching, and scan-correlated noise. We propose PhoST-Field, a self-supervised continuous 4D fluorescence restoration method that represents each voxel using its physical coordinates and actual slice acquisition time. An explicit observation model accounts for depth attenuation, dose-driven photobleaching, PSF convolution, exposure, and background, and fits digital measurements with a calibrated nonstationary Poisson--Gaussian likelihood. Correlation-protected 4D block cross-fitting isolates every target block and its correlated neighborhood from the model used for prediction. Low-capacity auxiliary fields and event protection prevent bleaching, attenuation, and background components from absorbing genuine dynamics. PhoST-Field exceeds SINF by 1.74 dB PSNR on fixed data with a high-SNR 3D+t reference and by 0.67 dB on FMD. In downstream live-cell imaging tasks, it achieves a segmentation F1 of 0.838 and reduces 3D tracking error by 17.4\%, demonstrating improved restoration, calibration, and downstream dynamic fidelity.
\end{abstract}

\section{Introduction}

Live 4D fluorescence microscopy records evolving three-dimensional structures \cite{Cao2020Atlas,Guan2025Map,Guan2025EmbSAM} but must balance resolution, acquisition rate, duration, and photon dose \cite{Lu2026Mesoscope}. Higher excitation improves photon counts but accelerates photobleaching and phototoxicity; lower dose increases shot noise, readout noise, and background. Moreover, sequential scanning assembles each nominal volume from slices acquired at different times, coupling axial position to biological motion. Supervised restoration benefits from paired low- and high-quality data \cite{Weigert2018,Chen2021}, yet live motion, division, and transients preclude a high-SNR reference at the same biological instant.

Self-supervised methods remove clean targets using paired noisy observations \cite{Lehtinen2018}, blind spots or J-invariance \cite{Krull2019,Batson2019}, and likelihood-based center reconstruction \cite{Laine2019,Krull2020}. Dynamic variants exploit neighboring frames or spatiotemporal context \cite{Lecoq2021,Li2021Neuron,Li2023DeepCAD,Eom2023}, while spatial sampling and temporal gradients reduce dependence on adjacent frames \cite{Li2023SRDTrans,Zhang2023DeepSeMi,Lee2025}. However, sequential 3D+t acquisition can violate their shared-signal and conditional-independence assumptions through motion, transient events, and scan-correlated noise. Most dynamic models operate on $x$--$y$--$t$ data; plane-wise application to 3D+t volumes loses continuous axial structure and actual slice timing. Volumetric networks restore individual time points \cite{Chen2021,Li2025Volume}, and continuous representations address several microscopy inverse problems ~\cite{Sitzmann2020,Kang2024,Cao2024NSTM,Cao2025MicroNeRF,Hu2026}. Neither class simultaneously preserves slice acquisition times and isolates correlated target measurements.

\begin{figure}[tb]
  \centering
  \includegraphics[width=0.4\textwidth]{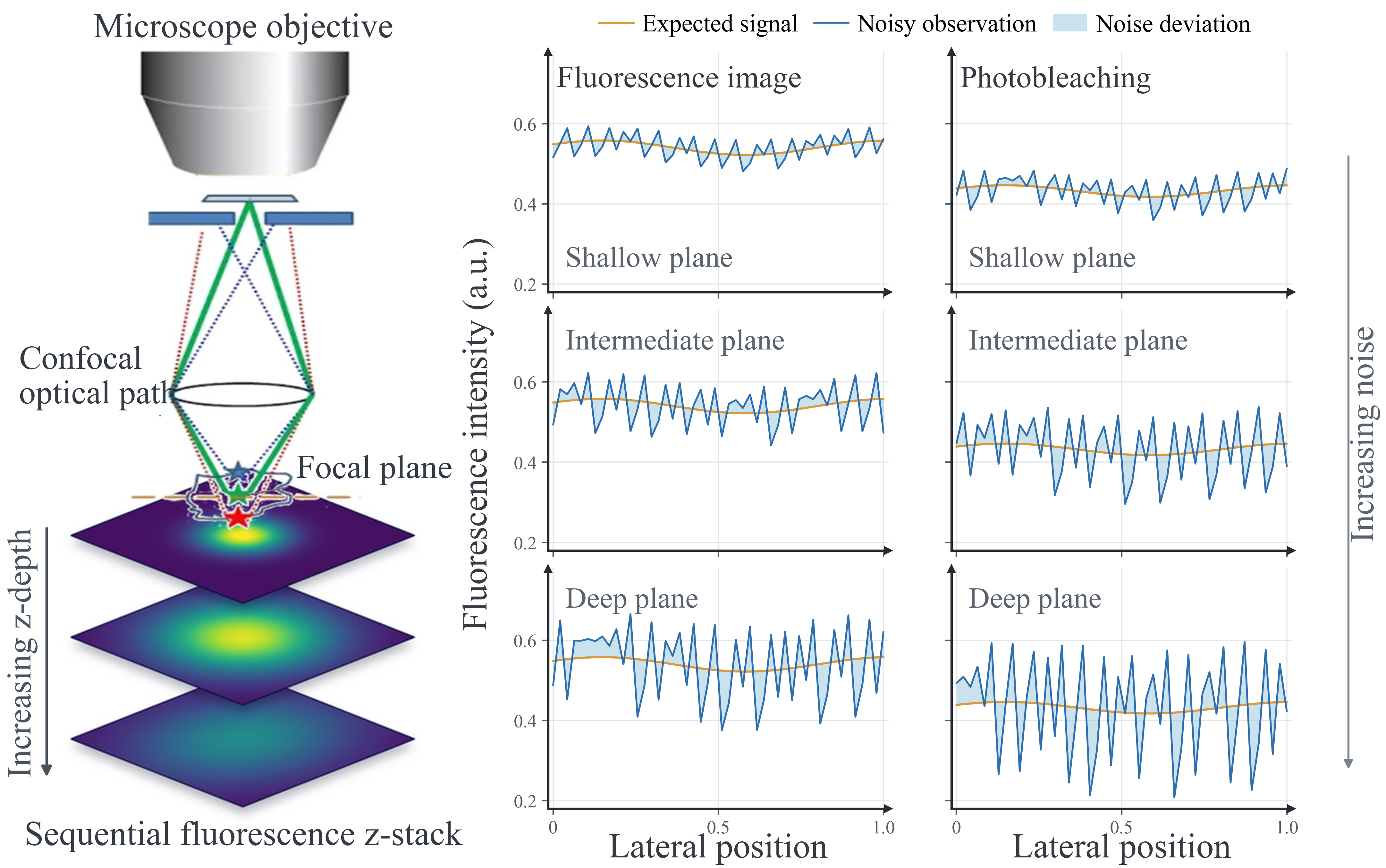}
  \caption{Nonstationary degradation in sequentially scanned, photon-limited 4D fluorescence microscopy. Slice-wise acquisition combines depth-dependent noise with cumulative photobleaching, so both the noise amplitude and expected signal vary across position and acquisition time.}
  \label{fig:degradation}
\end{figure}

Microscopy statistics are also nonstationary. FMD supports Poisson--Gaussian measurement modeling \cite{Zhang2019FMD}, but photon statistics vary with depth, exposure, background, and cumulative dose. Spatially heterogeneous, nonexponential photobleaching can further mimic slow biological dynamics \cite{Benson1985,Berglund2004}. Unconstrained correction may therefore absorb genuine global changes into the estimated bleaching component. Photon-limited 4D restoration must separate heteroscedastic noise and systematic attenuation from genuine dynamics without overstating bleaching identifiability (\figref{fig:degradation}).

PhoST-Field treats a single low-dose 3D+t acquisition as continuous statistical estimation. It queries each voxel by physical location and actual slice time, then applies attenuation, bleaching, PSF convolution, exposure, and background before a calibrated Poisson--Gaussian likelihood. Correlation-protected 4D block cross-fitting excludes each target and its correlated neighborhood from prediction. Empirically sized guard bands prevent leakage from scan-correlated measurements. Anchoring, smoothness, low-rank structure, dose monotonicity, and event protection constrain low-capacity attenuation, bleaching, and background fields without absorbing motion, division, or transient activity.

Our contributions are threefold:
\begin{enumerate}
    \item We formulate sequential 3D+t fluorescence restoration as continuous field estimation at physical coordinates and per-slice acquisition times, rather than treating each scanned volume as temporally synchronized.
    \item We introduce correlation-protected 4D block cross-fitting, which excludes both target blocks and their empirically correlated neighborhoods from direct access by coordinate-based predictors.
    \item We couple a calibrated nonstationary Poisson--Gaussian likelihood with low-capacity, event-protected attenuation, bleaching, and background fields under explicit identifiability limits.
\end{enumerate}

We evaluate fixed-sample 3D+t data with high-SNR references, FMD, and live Cell Tracking Challenge (CTC) data. Against SINF, PhoST-Field gains 1.74 dB on fixed-sample confocal data and 0.67 dB on FMD (\tabref{tab:fmd}). It also achieves a segmentation F1 of 0.838 and reduces live 3D tracking error by 17.4\%. Stratified results show the largest likelihood gains in deep, late, and low-count regions. Ablations associate improved inter-slice dynamics with native 4D representation and target-noise isolation with guarded cross-fitting. Transfer to unknown real degradations remains bounded by mismatch tests and independent paired validation.

\section{Related Work}

\subsection{Microscopy Image Formation and Bleaching Correction}

Live 4D fluorescence microscopy violates the assumption of a clean image with homogeneous noise. Sequential $z$ scanning assigns different acquisition times to slices and couples biological motion to PSF blur, depth attenuation, aberration, and background. Photon shot noise scales with signal, whereas read noise, offsets, and fixed-pattern effects remain instrument dependent. CoCoA jointly estimates specimen structure and optical aberrations within such a forward model \cite{Kang2024}.

Noise and illumination are also nonstationary. FMD supports Poisson--Gaussian modeling on real fluorescence data \cite{Zhang2019FMD}, while bleaching varies spatially within cells and can exhibit nonexponential aggregate decay \cite{Benson1985,Berglund2004}. BaSiC estimates shading and temporal background drift \cite{Peng2017}, and the ImageJ plugin provides ratio, exponential-fit, and histogram-matching corrections \cite{Miura2020}. However, treating bleaching as post-hoc correction can confound it with genuine global intensity dynamics.

\subsection{Denoising and Dynamic Microscopy Restoration}

Noise2Noise learns without clean targets when paired observations share a latent signal and satisfy a conditional-statistic requirement \cite{Lehtinen2018}. Noise2Void and Noise2Self instead predict masked pixels through blind spots or J-invariance \cite{Krull2019,Batson2019}; likelihood-based variants reincorporate the center measurement \cite{Laine2019,Krull2020}. Noisier2Noise analytically corrects estimates learned from added corruption \cite{Moran2020}, while Recorrupted-to-Recorrupted supports signal-dependent noise through related re-corruptions \cite{Pang2021}. ZS-DeconvNet combines this strategy with a PSF model and Hessian prior \cite{Qiao2024}.

Dynamic methods often rely on temporal redundancy. DeepInterpolation and DeepCAD variants learn from neighboring frames \cite{Lecoq2021,Li2021Neuron,Li2023DeepCAD}; SUPPORT constructs unbiased spatiotemporal predictions \cite{Eom2023}. SRDTrans uses orthogonal sampling \cite{Li2023SRDTrans}, DeepSeMi an off-center blind spot \cite{Zhang2023DeepSeMi}, TeD temporal-gradient weighting \cite{Lee2025}, and FAST mixed sampling for real-time inference \cite{Wang2025FAST}. Most operate on discrete $x$--$y$--$t$ patches, and common 3D+t implementations process each $z$ plane independently before reassembling the volume. Rapid motion, sparse sampling, transient events, and scan-correlated noise therefore weaken shared-signal assumptions. LF-denoising avoids temporal redundancy using spatial-angular pairs, but requires light-field hardware \cite{Lu2025LF}.

Volumetric methods add structural or physical priors. Hessian-SIM couples structural continuity to structured illumination \cite{Huang2018}; multiresolution and rapid deconvolution address sparse reconstruction and multiview fusion \cite{Hou2024MRA,Guo2020}. 3D-RCAN and Volume Tells process volumes for denoising and axial super-resolution \cite{Chen2021,Li2025Volume}, whereas Recover Cell Tensor uses score-based tensor completion \cite{Wang2026RCT}. RLN, DeAbe, HD2Net, 3D-ADE, and DeepIso incorporate projection models, depth-dependent aberrations, adaptive PSFs, or internal learning \cite{Li2022,Guo2025,Hou2025HD2Net,Hou2026ADE,Wei2026}. These approaches chiefly restore individual volumes rather than continuous asynchronous 4D acquisitions.

\subsection{Continuous Neural Fields for Microscopy}

Implicit neural representations model pixels or voxels as continuous functions. SIREN captures high-frequency signals and derivatives with periodic activations, enabling differentiable queries at irregular coordinates \cite{Sitzmann2020}. This continuous parameterization offers a common substrate for representation and physical constraints. Beyond microscopy, spatiotemporal INRs support scan-specific dynamic MRI reconstruction, while neural fields coupled with differentiable physical solvers enable label-free inverse reconstruction \cite{Feng2025DynINR,Zhong2026NeFTY}. In microscopy, CoCoA estimates structure and aberrations, NSTM models dynamic multi-shot acquisition, and MicroNeRF reconstructs fluorescence density with optical constraints \cite{Kang2024,Cao2024NSTM,Cao2025MicroNeRF}.

SINF combines a blind-spot field, temporal embeddings, and cross-frame graphs for $x$--$y$--$t$ denoising \cite{Hu2026}. GIF integrates a field with multiview light-sheet formation \cite{Zhu2026}, while CellINR suppresses photo-induced artifacts using a sample-specific 4D representation \cite{Zhao2025CellINR}. PhoST-Field instead combines native $x$--$y$--$z$--$t$ coordinates and actual slice times with nonstationary photon statistics and correlation-protected cross-fitting.

\begin{figure*}[tb]
  \centering
  \includegraphics[width=0.8\textwidth]{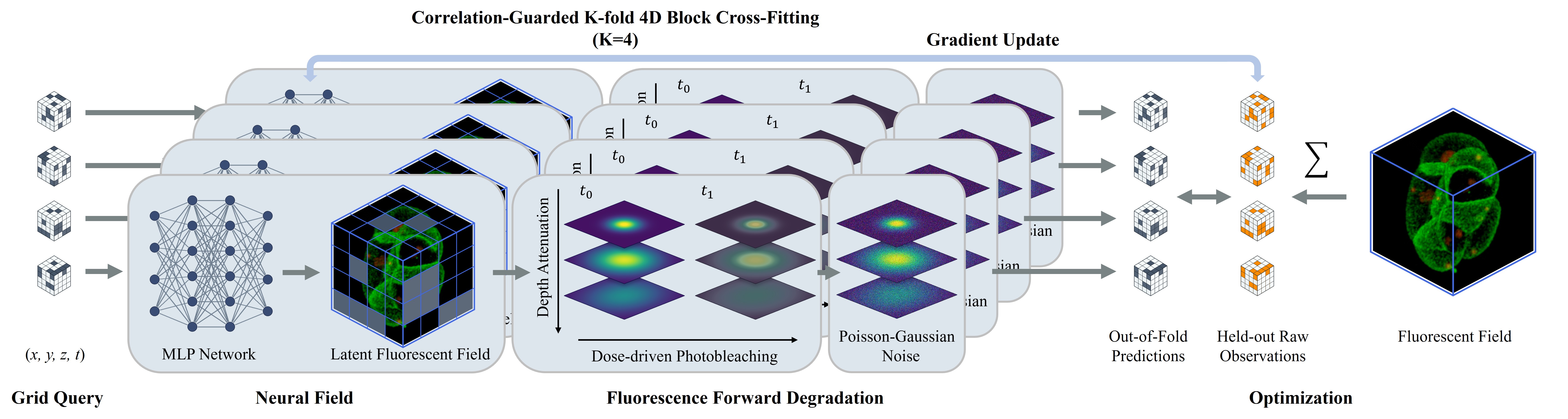}
  \caption{Overview of PhoST-Field. The model queries a continuous fluorescence field at the actual $x$--$y$--$z$--$t$ coordinates and optimizes it using correlation-protected 4D block cross-fitting, a dose-driven bleaching model, and a Poisson--Gaussian observation likelihood.}
  \label{fig:overview}
\end{figure*}

\section{Method}

PhoST-Field models one sequentially scanned, photon-limited 3D+t observation using native coordinates, slice times, nonstationary likelihoods, guarded prediction, and constrained bleaching decomposition (\figref{fig:overview}).

\subsection{Problem Formulation}

Given a four-dimensional fluorescence observation acquired at low dose,
\begin{equation}
\mathcal Y=\{y_i,\mathbf c_i,\mathbf m_i\}_{i=1}^{N},
\qquad \mathbf c_i=(x_i,y_i,z_i,\tau_i),
\label{eq:observations}
\end{equation}
where $y_i$ is a digital measurement, $\mathbf c_i$ its physical space--time coordinate, and $\mathbf m_i$ the exposure, gain, scan order, laser power, and dose metadata. We report observation-domain, background-corrected, and anchored relative-latent estimates separately from deconvolved or supersampled outputs.

\subsection{Continuous 4D Field with Actual Acquisition Times}

For axial plane $z$ in volume $n$, define its acquisition time as
\begin{equation}
\tau_{z,n}=T_n+\delta_{z,n},
\label{eq:slice-time}
\end{equation}
where $T_n$ is the volume start time and $\delta_{z,n}$ follows from scan direction, switching, and dwell time. We use plane-level timing unless row or pixel timestamps are available. A nonnegative coordinate network represents fluorescence as
\begin{equation}
\begin{aligned}
F_{\theta}(\mathbf r,\tau)&=\operatorname{softplus}\!\left[f_{\theta}\!\left(\gamma_s(\mathbf r),\gamma_t(\tau),\mathbf z_{\mathrm{ctx}}\right)\right],\\
\mathbf r&=(x,y,z),
\end{aligned}
\label{eq:field}
\end{equation}
where $\gamma_s$ and $\gamma_t$ encode space and time, and $\mathbf z_{\mathrm{ctx}}$ comes from a masked 4D neighborhood. A lightweight MLP queries a multiresolution grid normalized by voxel size and sampling interval. Slice timing lets inter-slice changes be modeled along the temporal axis rather than collapsed into a single volume time.

An event-adaptive robust regularizer limits isolated-noise fitting:
\begin{multline}
\mathcal R_F=\sum_i \rho_{\delta}\!\left(\|\nabla_{\mathbf r}F_{\theta}(\mathbf c_i)\|_2\right) \\
{}+\eta_t\sum_i w_i^{\mathrm{stable}}\rho_{\delta}\!\left(\left|\partial_{\tau}^2F_{\theta}(\mathbf c_i)\right|\right),
\label{eq:field-reg}
\end{multline}
Here, $\rho_\delta$ is Huber or Charbonnier. Temporal smoothing applies only to stable regions, leaving rapid changes likelihood-driven.

\subsection{Microscopy Forward Model}

Let $A_{\psi}(z)$ denote depth attenuation and $B_{\phi}(\mathbf r,D)$ the unbleached fraction at cumulative dose $D$. Their product with the latent field gives
\begin{equation}
S(\mathbf r,\tau)=A_{\psi}(z)B_{\phi}(\mathbf r,D_{\tau})F_{\theta}(\mathbf r,\tau).
\label{eq:effective-field}
\end{equation}
We parameterize depth attenuation monotonically:
\begin{equation}
\begin{aligned}
A_{\psi}(z)&=\exp\!\left[-\int_0^z\operatorname{softplus}(a_{\psi}(u))\,du\right],\\
A_{\psi}(0)&=1.
\end{aligned}
\label{eq:attenuation}
\end{equation}
Bleaching is driven by dose rather than frame index:
\begin{equation}
\begin{aligned}
B_{\phi}(\mathbf r,D)&=\exp\!\left[-\int_0^D\kappa_{\phi}(\mathbf r,u)\,du\right],\\
B_{\phi}(\mathbf r,0)&=1,\qquad \kappa_{\phi}\geq0.
\end{aligned}
\label{eq:bleaching}
\end{equation}
The rate $\kappa_{\phi}$ uses low-resolution spatial B-splines and few smooth dose bases, giving it lower capacity than $F_\theta$.

For a nonnegative normalized PSF $h_{\omega}$, the expected photoelectron count at pixel $i$ is
\begin{equation}
\mu_i=e_i\!\int h_{\omega}(\mathbf r_i-\mathbf r';z_i,\tau_i)S(\mathbf r',\tau_i)\,d\mathbf r'
+\beta_{\eta}(\mathbf r_i,\tau_i),
\label{eq:forward}
\end{equation}
Here, $e_i$ combines exposure and excitation, while $\beta_\eta\geq0$ models autofluorescence, out-of-focus light, and dark current. Spatial-gradient and temporal-curvature penalties regularize this background. Bead calibration fixes $h_\omega$; otherwise, only its lateral and axial widths are optimized to avoid coupling with structure and attenuation.

\subsection{Nonstationary Poisson--Gaussian Likelihood}

Photon counting precedes Gaussian readout noise:
\begin{align}
n_i&\sim\operatorname{Poisson}(\mu_i),\label{eq:poisson}\\
y_i&=o_i+g_i n_i+\epsilon_i,\qquad \epsilon_i\sim\mathcal N(0,\sigma_i^2),
\label{eq:camera}
\end{align}
where $g_i$, $o_i$, and $\sigma_i$ are gain, offset, and readout-noise standard deviation. Marginalizing $n_i$ gives
\begin{equation}
p(y_i\mid\mu_i)=\sum_{n=0}^{\infty}\frac{\mu_i^n e^{-\mu_i}}{n!}
\mathcal N(y_i;o_i+g_i n,\sigma_i^2).
\label{eq:pg}
\end{equation}
We evaluate Equation~\ref{eq:pg} by adaptive truncation at low counts and controlled Gaussian or saddlepoint approximation at high counts. Dark frames, uniform images, and photon-transfer curves calibrate $g_i$, $o_i$, and $\sigma_i$. With limited calibration, global or piecewise-constant values are fixed before optimization. Saturated measurements use a right-censored likelihood or are excluded. The per-voxel loss is
\begin{equation}
\ell_{\mathrm{PG}}(y_i,\mu_i)=-\log p(y_i\mid\mu_i).
\label{eq:nll}
\end{equation}
Dependence on $\mu_i$, $g_i$, and $\sigma_i$ captures spatial heteroscedasticity; 
\figref{fig:overview} summarizes the calibrated imaging path.

\subsection{Self-Supervision by 4D Block Cross-Fitting}

Center masking cannot prevent memorization through coordinates and shared parameters. We instead partition observations for $K$-fold 4D block cross-fitting:
\begin{equation}
\Omega=\bigcup_{k=1}^{K}\Omega_k,
\qquad \Omega_j\cap\Omega_k=\varnothing\quad(j\neq k),
\label{eq:folds}
\end{equation}
Each fold interleaves voxel blocks across $x$, $y$, $z$, and $t$. For target fold $\Omega_k$, define
\begin{equation}
G(\Omega_k)=\{\mathbf c:d_{\infty}(\mathbf c,\Omega_k)\leq\mathbf h\},
\label{eq:guard}
\end{equation}
where $\mathbf h=(h_x,h_y,h_z,h_t)$ covers the correlation radius estimated from dark, uniform, or repeated static frames. Model $k$ uses
\begin{equation}
\mathcal T_k=\Omega\setminus G(\Omega_k).
\label{eq:training-set}
\end{equation}
Inside $G(\Omega_k)$, intensities become mask tokens with binary missingness indicators. Thus $\mathbf z_{\mathrm{ctx}}$, receptive fields, caches, and coordinate features cannot access targets.

Fold parameters are estimated by
\begin{equation}
\Theta_k^*=\arg\min_{\Theta_k}\sum_{i:\mathbf c_i\in\mathcal T_k}
\ell_{\mathrm{PG}}(y_i,\mu_i(\Theta_k))+\mathcal R(\Theta_k).
\label{eq:fold-objective}
\end{equation}
Each target is predicted without its voxel or guard region:
\begin{equation}
\widehat F(\mathbf c_i)=F_{\theta_k^*}(\mathbf c_i),\qquad \mathbf c_i\in\Omega_k.
\label{eq:oof}
\end{equation}
Validation within $\mathcal T_k$ controls early stopping and hyperparameters. Fold models run independently in parallel; a cheaper random-block single-model variant is reported separately.

\subsection{Identifiability of Bleaching and Genuine Dynamics}

The single-observation decomposition $A_{\psi}B_{\phi}F_{\theta}$ is nonunique. Equations~\ref{eq:attenuation} and \ref{eq:bleaching} remove only part of its scale freedom, requiring operational anchors.

\paragraph{Scale and instrument anchors.} We fix $A_{\psi}(0)=1$, $B_{\phi}(\mathbf r,0)=1$, the PSF integral, and calibrated gain. External anchors include fixed-sample calibration, stable channels or regions, and fluorescent beads. Without one, correction remains relative.

\paragraph{Low-dimensional bleaching prior.} Spatial, dose, and low-rank penalties constrain the bleaching rate:
\begin{equation}
\mathcal R_B=\lambda_{Bs}\|\nabla_{\mathbf r}\kappa_{\phi}\|_2^2+
\lambda_{BD}\|\partial_D\kappa_{\phi}\|_2^2+
\lambda_{Br}\|\mathbf K_{\phi}\|_*.
\label{eq:bleach-reg}
\end{equation}
This restricts bleaching to slow, monotone, low-dimensional variation.

\paragraph{Event protection.} From the current latent field, compute a normalized dynamic score
\begin{equation}
s_i=\frac{|D_{\tau}\log(F_{\theta}(\mathbf c_i)+\varepsilon)|}
{\operatorname{MAD}_{\mathcal N(i)}[D_{\tau}\log(F_{\theta}+\varepsilon)]+\varepsilon},
\label{eq:event-score}
\end{equation}
and a stop-gradient stability weight
\begin{equation}
w_i^{\mathrm{stable}}=1-\operatorname{sigmoid}\!\left(\frac{s_i-\tau_s}{q_s}\right).
\label{eq:stable-weight}
\end{equation}
Only stable regions update auxiliary branches; all visible observations update $F_{\theta}$. This protects motion, division, and calcium transients.

\paragraph{Non-identifiable case.} Single-channel data cannot separate a slow global biological decline from bleaching. Dose anchoring and event protection help only for local or rapid changes. We test this limit using known-bleaching simulations, reference beads, and sensitivity analyses.

\subsection{Overall Objective and Optimization}

For each fold, the field objective is
\begin{equation}
\mathcal L_F^{(k)}=\sum_{i\in\mathcal T_k}\ell_{\mathrm{PG}}(y_i,\mu_i)+\lambda_F\mathcal R_F,
\label{eq:field-objective}
\end{equation}
and the nuisance-field objective is
\begin{multline}
\mathcal L_{\mathrm{nuis}}^{(k)}=\sum_{i\in\mathcal T_k}w_i^{\mathrm{stable}}
\ell_{\mathrm{PG}}(y_i,\mu_i)+\lambda_A\mathcal R_A\\
{}+\lambda_B\mathcal R_B+\lambda_{\mathrm{bg}}\mathcal R_{\mathrm{bg}}.
\label{eq:nuisance-objective}
\end{multline}
Two-timescale block-coordinate optimization initializes offset and background from dark frames and low-intensity quantiles, with $A=B=1$. Equation~\ref{eq:field-objective} updates $F_{\theta}$ before Equations~\ref{eq:event-score} and \ref{eq:stable-weight} refresh stability weights. Every $Q$ steps, stopped gradients through $F_{\theta}$ allow Equation~\ref{eq:nuisance-objective} to update auxiliary fields. Per-fold visible validation coordinates control early stopping. This nonconvex procedure guarantees neither global convergence nor unique decomposition.

\subsection{Inference}

\begin{figure}[tb]
  \centering
  \includegraphics[width=0.4\textwidth]{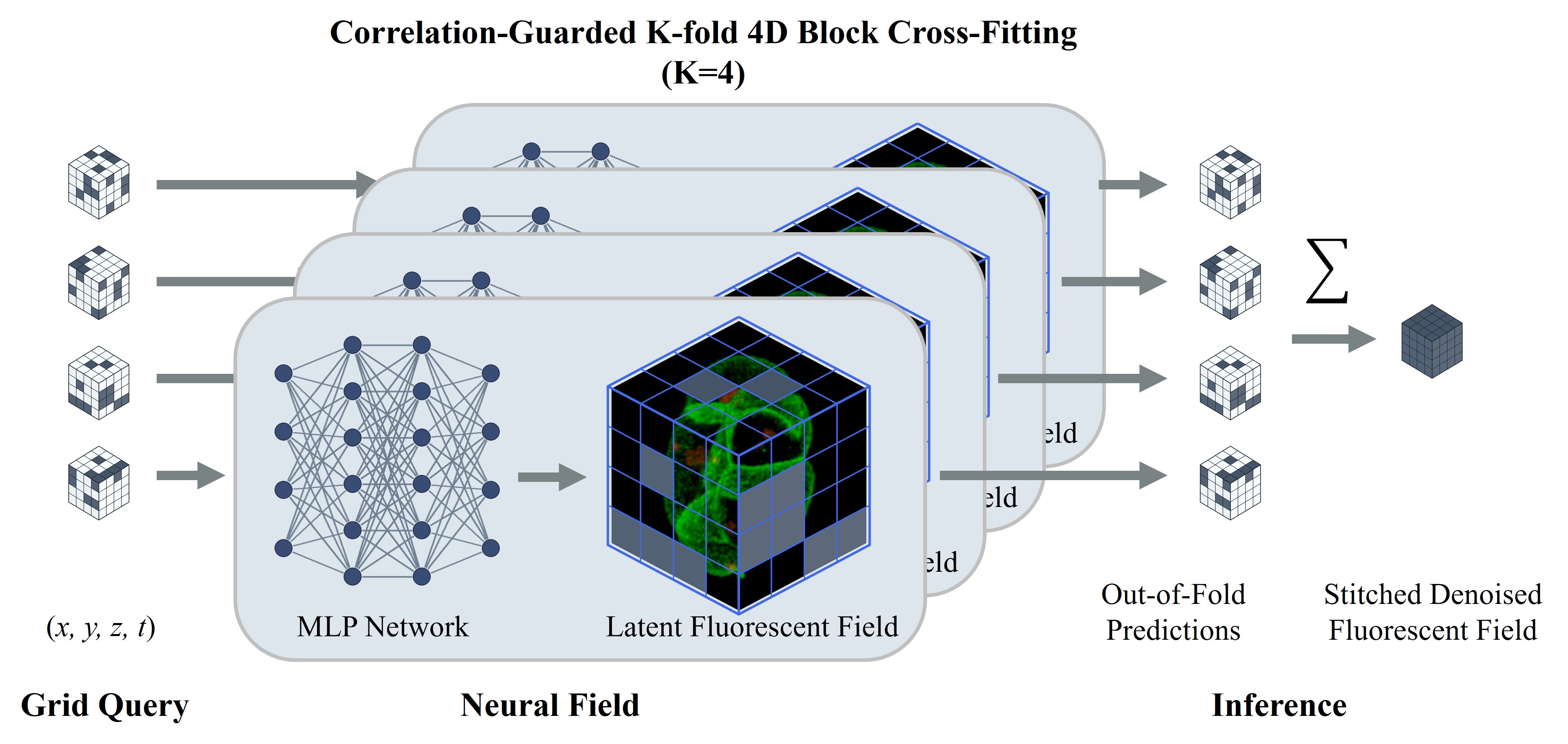}
  \caption{Correlation-protected 4D block cross-fitting and out-of-fold inference. Each fold model predicts target blocks and guard neighborhoods excluded from its training set; the fold outputs are then assembled into a complete denoised fluorescence field.}
  \label{fig:crossfit}
\end{figure}

For $\mathbf c_i\in\Omega_k$, the observation-domain conditional mean is
\begin{equation}
\widehat Y_i^{\mathrm{den}}=o_i+g_i\!\left[e_i\mathcal H_{\omega}(A_{\psi}B_{\phi}\widehat F)_i+\beta_{\eta}(\mathbf c_i)\right].
\label{eq:inference}
\end{equation}
Removing $\beta_{\eta}$ gives the background-corrected observation; $\widehat F_i$ is the anchored relative field. We evaluate denoising against high-SNR references and bleaching separately. Out-of-fold predictions are assembled on the original grid (\figref{fig:crossfit}).

\section{Experimental Setup}

\subsection{Datasets}

We evaluate three tiers (\tabref{tab:data}): fixed-sample 3D+t data with high-SNR 3D references (A), fixed FMD specimens (B), and live CTC 3D+t sequences (C). Tier A tests photon-limited restoration, Tier B real-noise calibration, and Tier C downstream dynamic fidelity. Scale summaries count each $z$ slice as a frame, while training and inference use original volumes and acquisition times.

\begin{table}[tb]
\centering
\caption{Composition and scale of the evaluation data. A--C denote the three data tiers; dashes indicate quantities not applicable to 2D FMD.}
\label{tab:data}
\compacttablestyle
\setlength{\tabcolsep}{3pt}
\resizebox{0.35\textwidth}{!}{%
\begin{tabular}{lrrrr}
& \multicolumn{4}{c}{Evaluation Scale} \\
\cmidrule(lr){2-5}
Dataset & Frames & Seq. & Vol. & Time pts. \\
\midrule
\rowcolor{tableStripe}
A: Fixed 3D+t & 150,400 & 8 & 1,600 & 1,600 \\
B: FMD & 60,528 & -- & -- & -- \\
\rowcolor{tableStripe}
C: A549 & 3,690 & 4 & 120 & 120 \\
C: CE & 26,730 & 4 & 830 & 830 \\
\midrule
\rowcolor{tableHighlight}
\textbf{Total} & \textbf{241,348} & \textbf{16} & \textbf{2,550} & \textbf{2,550} \\
\bottomrule[0.8pt]
\end{tabular}
}
\end{table}

\paragraph{A: Fixed-sample 3D+t data with a high-SNR reference.} Tier A contains eight fixed specimens imaged by confocal, two-photon, or wide-field microscopy. Each provides one high-exposure, high-SNR 3D structural reference and 200 subsequent low-exposure volumes. Volumes measure $712\times512\times94$, totaling eight 3D+t sequences, 1,600 volumes, and 150,400 slices. The reference supports structural metrics, not model fitting or selection; bleaching is evaluated from the low-exposure series.

\begin{figure}[tb]
  \centering
  \includegraphics[width=0.35\textwidth]{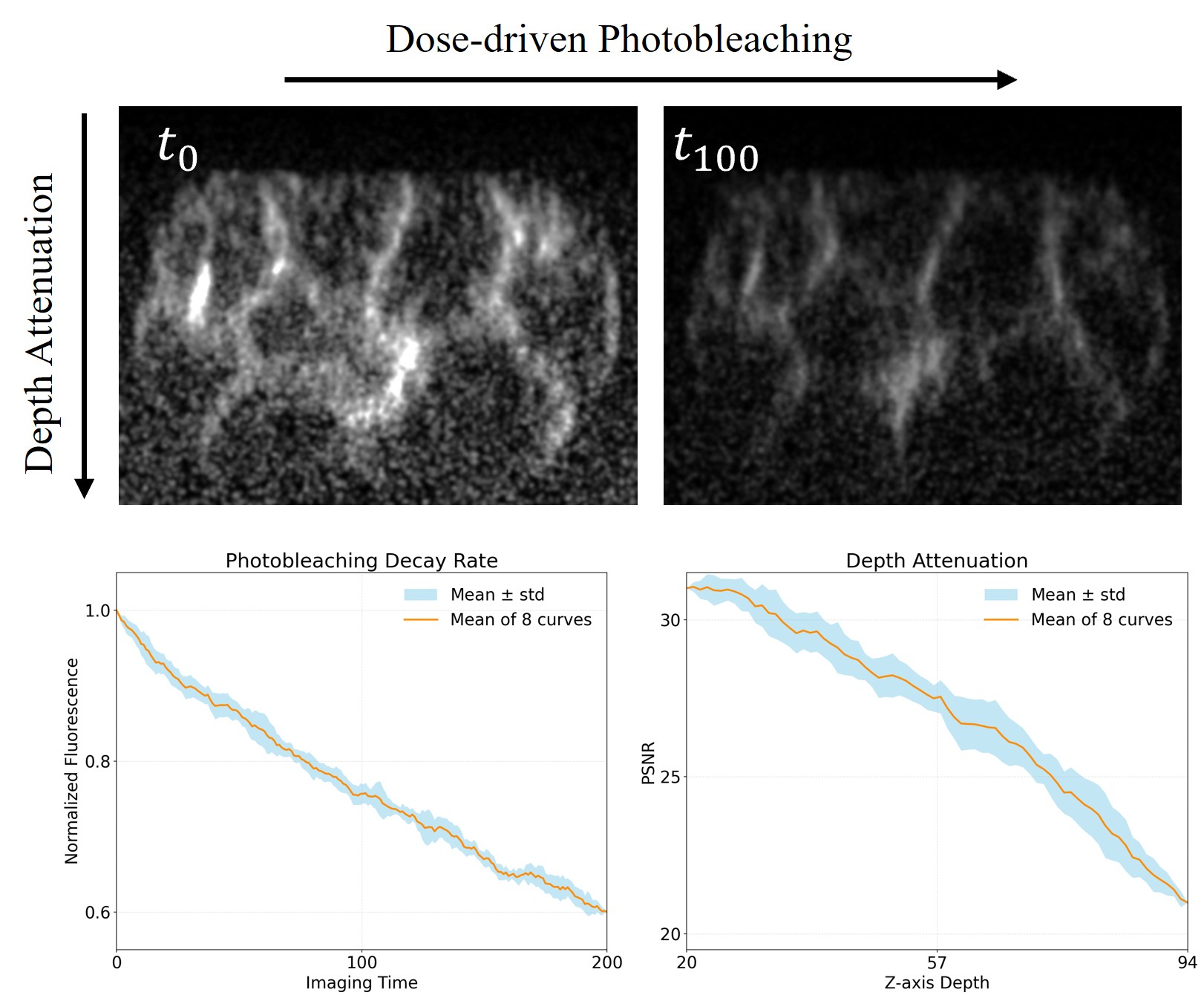}
  \caption{Photobleaching and depth attenuation in fixed-sample low-exposure 3D+t data. Representative early and late observations are shown with normalized fluorescence over time and slice-wise PSNR versus axial depth, aggregated over eight specimens.}
  \label{fig:data-degradation}
\end{figure}

Photobleaching is measured relative to the first low-exposure volume using background-corrected foreground intensity and a one-sided paired $t$-test across eight specimens. The null states that mean fluorescence does not decrease. Significance occurs at time points 11 ($p=0.0497$, $\alpha=0.05$), 49 ($p=0.0099$, $\alpha=0.01$), and 95 ($p=0.00097$, $\alpha=0.001$). Mean nonzero intensity falls from 51.4 at $t=0$ to 30.1 at $t=200$ (41.4\%; \figref{fig:data-degradation}), motivating complete sequences and time-varying bleaching.

For axial analysis, each first low-exposure volume and its 3D reference are normalized to $[0,255]$ before slice-wise PSNR. Evaluation starts at slice 20 because earlier slices contain no valid fluorescence. Across eight specimens, PSNR falls from 33.2 to 23.5 dB with depth (\figref{fig:data-degradation}), reflecting scattering, absorption, out-of-focus background, and reduced effective SNR.

\paragraph{B: Repeated fixed-specimen FMD acquisitions.} Tier B comprises 12 confocal, two-photon, and wide-field FMD datasets~\cite{Zhang2019FMD}: 60,528 single-channel $512\times512$ images with avg50 references. Across noise conditions, we report PSNR, SSIM, NRMSE, residual correlation, and held-out NLL. One complete field per microscope type is tested, defaulting to field 19. Without genuine motion, this tier assesses 2D restoration and calibration only.

\paragraph{C: Live CTC 3D+t data.} Fluo-C3DH-A549 provides 3,690 slices from four 30-time-point sequences (120 volumes). Fluo-N3DH-CE provides 26,730 embryo slices from four sequences of 250, 250, 190, and 140 time points (830 volumes). Tier C totals 30,420 frames, eight sequences, and 950 volumes. A549 supports migration, segmentation, and tracking \cite{Castilla2019}; CE supports division, lineage, and volume analysis \cite{Murray2008}. Labels supervise only downstream tasks, never denoising.

Live data lack synchronized clean voxel references, so we report segmentation F1, 3D tracking error, instance-volume bias, not PSNR. Splits use complete specimens or time series; fields, volumes, and neighboring time points never cross training, validation, and test sets. Tiers A, B, and C respectively test referenced restoration, real-noise calibration, and downstream utility.

\begin{table*}[tb]
\centering
\caption{Quantitative comparison on fixed-sample 3D+t data with high-SNR references. P, S, and E denote PSNR, 3D SSIM, and NRMSE, respectively.}
\label{tab:fixed}
\compacttablestyle
\setlength{\tabcolsep}{1.8pt}
\resizebox{0.7\textwidth}{!}{%
\begin{tabular}{llllrrrrrrrrr}
& & & & \multicolumn{3}{c}{Confocal} & \multicolumn{3}{c}{Two-photon} & \multicolumn{3}{c}{Wide-field} \\
\cmidrule(lr){5-7}\cmidrule(lr){8-10}\cmidrule(lr){11-13}
Method & Venue & Native domain & Supervision & P & S & E & P & S & E & P & S & E \\
\midrule
\rowcolor{tableStripe}
PN2V & FCS'20 & plane & probabilistic blind spot & 27.84 & .842 & .143 & 27.51 & .831 & .151 & 26.96 & .814 & .162 \\
DeepCAD-RT & NB'23 & $xyt$ & temporal pairs & 29.12 & .873 & .122 & 28.82 & .862 & .129 & 28.21 & .847 & .139 \\
\rowcolor{tableStripe}
SRDTrans & NCS'23 & $xyt$ & spatial redundancy & 29.68 & .884 & .114 & 29.34 & .874 & .121 & 28.76 & .859 & .131 \\
TeD & PhotoniX'25 & $xyt$ & temporal gradient & 30.05 & .892 & .108 & 29.73 & .882 & .115 & 29.14 & .868 & .124 \\
\rowcolor{tableStripe}
FAST & NC'25 & $xyt$ & mixed space--time & 29.91 & .889 & .110 & 29.59 & .879 & .117 & 29.02 & .865 & .127 \\
SINF & TPAMI'26 &  $xyt$ & blind-spot field & 30.44 & .901 & .101 & 30.08 & .892 & .108 & 29.51 & .878 & .118 \\
\rowcolor{tableStripe}
PhoST-Field (plane) & Ours &  $xyt$ & cross-fitted NLL & 30.87 & .909 & .096 & 30.52 & .900 & .102 & 29.96 & .887 & .111 \\
\rowcolor{tableHighlight}
\textbf{PhoST-Field} & \textbf{Ours} & \textbf{$xyzt$} & \textbf{cross-fitted NLL} & \textbf{32.18} & \textbf{.928} & \textbf{.082} & \textbf{31.91} & \textbf{.921} & \textbf{.087} & \textbf{31.37} & \textbf{.911} & \textbf{.094} \\
\bottomrule[0.8pt]
\end{tabular}
}
\end{table*}

\begin{table}[tb]
\centering
\caption{Restoration quality and statistical calibration on fixed FMD specimens. Arrows indicate the preferred direction, and the best result is boldfaced.}
\label{tab:fmd}
\compacttablestyle
\setlength{\tabcolsep}{3pt}
\resizebox{\columnwidth}{!}{%
\begin{tabular}{llrrrr}
Method & Venue & PSNR $\uparrow$ & SSIM $\uparrow$ & Residual corr.\ $\downarrow$ & Held-out NLL $\downarrow$ \\
\midrule
\rowcolor{tableStripe}
PN2V & FCS'20 & 31.42 & 0.885 & 0.118 & 2.06 \\
DeepCAD-RT & NB'23 & 32.58 & 0.902 & 0.104 & 1.94 \\
\rowcolor{tableStripe}
SRDTrans & NCS'23 & 33.10 & 0.910 & 0.091 & 1.88 \\
TeD & PhotoniX'25 & 33.37 & 0.915 & 0.087 & 1.83 \\
\rowcolor{tableStripe}
FAST & NC'25 & 33.22 & 0.913 & 0.089 & 1.85 \\
SINF & TPAMI'26 & 33.61 & 0.920 & 0.078 & 1.79 \\
\rowcolor{tableHighlight}
\textbf{PhoST-Field} & \textbf{Ours} & \textbf{34.28} & \textbf{0.931} & \textbf{0.041} & \textbf{1.62} \\
\bottomrule[0.8pt]
\end{tabular}
}
\end{table}

\begin{figure*}[tb]
  \centering
  \includegraphics[width=0.75\textwidth]{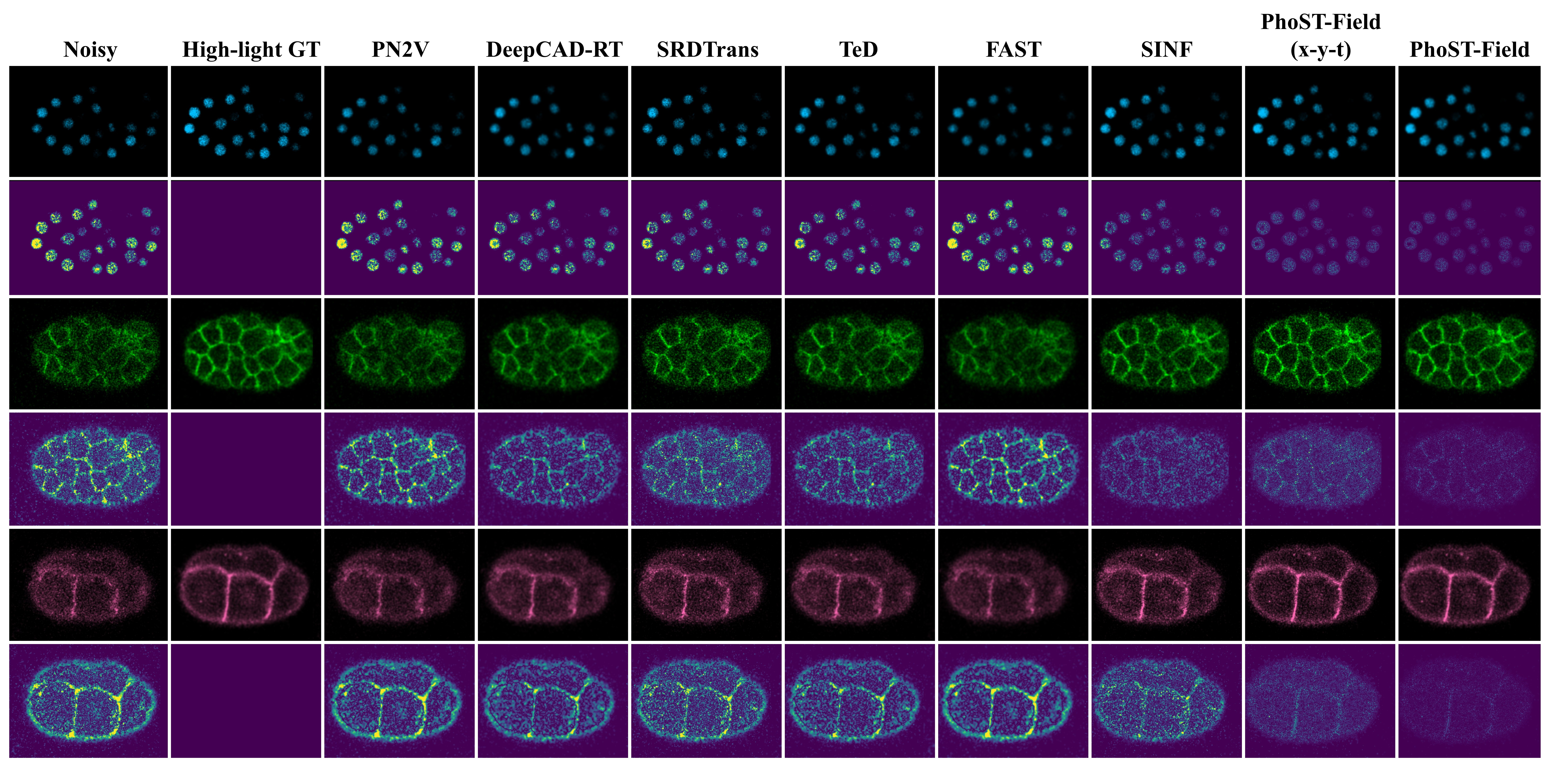}
  \caption{Qualitative comparison on fixed-sample 3D+t data with high-SNR references. Rows show confocal, two-photon, and wide-field data; columns show noisy input, reference, baselines, plane-wise PhoST-Field, the full model, and error maps.}
  \label{fig:qualitative}
\end{figure*}

\subsection{Baselines}

The three self-supervised baseline paradigms span probabilistic blind spots (PN2V), spatial or temporal redundancy (DeepCAD-RT, SRDTrans, TeD, FAST), and continuous $x$--$y$--$t$ fields (SINF). All use identical splits, original-grid evaluation, public implementations, and recommended settings. Methods limited to 2D or $x$--$y$--$t$ process $z$ planes independently and reassemble them in scan order without inter-slice postprocessing. Live experiments include raw input to quantify denoising effects.

\section{Results}

\subsection{Fixed-Sample 3D+t Restoration}

PhoST-Field led all metrics across confocal, two-photon, and wide-field data (\tabref{tab:fixed}). On confocal data relative to SINF, PSNR rose from 30.44 to 32.18 dB, 3D SSIM from 0.901 to 0.928, and NRMSE fell from 0.101 to 0.082 (18.8\%). Two-photon and wide-field PSNR increased by 1.83 and 1.86 dB, respectively. \figref{fig:qualitative} shows improved boundaries, intracellular structure, and weak deep signals without indiscriminate volumetric smoothing.
Across all three modalities, SSIM and NRMSE changed in the same favorable direction as PSNR.

The native 4D model exceeded its parameter-matched plane-wise variant by 1.31 dB, with gains concentrated in deep, axially continuous structures. The plane-wise variant still exceeded SINF by 0.43 dB, isolating benefits from calibrated likelihood and cross-fitting before axial coupling. PN2V reached 27.84 dB, while SINF lacked inter-slice structure and acquisition offsets. These comparisons separate within-plane statistical gains from the additional contribution of native axial modeling.

\subsection{Depth- and Time-Stratified Analysis}

\begin{table}[tb]
\centering
\caption{PSNR stratified by depth and acquisition time. The stationary and nonstationary columns use the corresponding NLL.}
\label{tab:strata}
\compacttablestyle
\setlength{\tabcolsep}{4pt}
\resizebox{0.4\textwidth}{!}{%
\begin{tabular}{lrrr}
& \multicolumn{3}{c}{PSNR (dB)} \\
\cmidrule(lr){2-4}
Condition & Stationary & Nonstationary & Full \\
\midrule
\rowcolor{tableStripe}
Shallow/early & 33.10 & 33.28 & \textbf{33.54} \\
Deep/early & 29.02 & 30.14 & \textbf{30.67} \\
\rowcolor{tableStripe}
Shallow/late & 31.84 & 32.35 & \textbf{32.71} \\
Deep/late & 26.73 & 28.52 & \textbf{29.04} \\
\bottomrule[0.8pt]
\end{tabular}
}
\end{table}

The nonstationary NLL gained 0.18 dB in shallow/early, 1.12 dB in deep/early, 0.51 dB in shallow/late, and 1.79 dB in deep/late regions (\tabref{tab:strata}). Depth--time and photon-bin analyses confirmed increasing heteroscedasticity from attenuation, bleaching, and low photon counts. Adding native 4D representation raised deep/late PSNR from 28.52 to 29.04 dB. Thus location-dependent noise and inter-slice modeling provided complementary gains.

\begin{figure}[tb]
  \centering
  \includegraphics[width=0.4\textwidth]{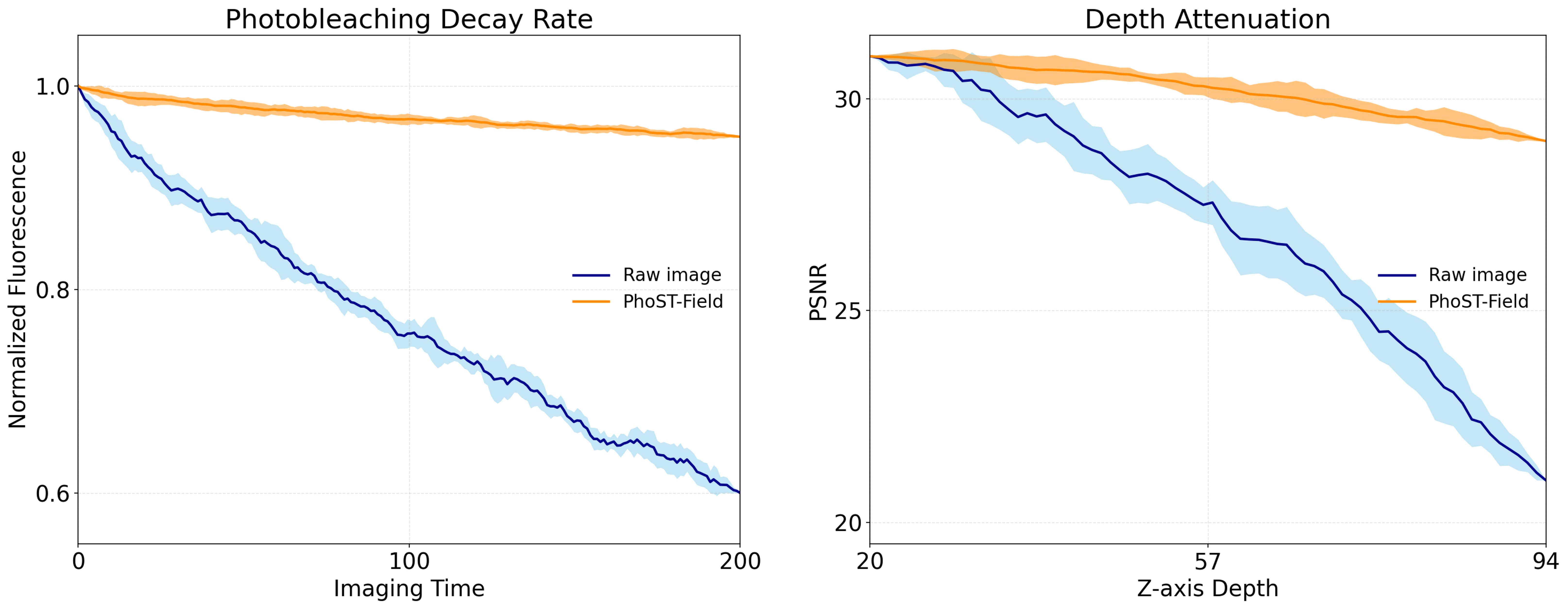}
  \caption{Aggregate photobleaching and depth-attenuation trends. Left: normalized fluorescence versus acquisition time for raw observations and PhoST-Field outputs. Right: slice-wise PSNR along $z$. Shading shows between-specimen variation.}
  \label{fig:trends}
\end{figure}

Stationary noise was adequate only in shallow, high-SNR regions; the full model led every stratum. Its advantage increased with depth and cumulative dose, where fixed variance increasingly overconstrained weak signals. Corrected intensity remained stable until time point 191 ($p=0.0499$, $\alpha=0.05$; \figref{fig:trends}), and deep-slice PSNR reached 29.5 dB. The dominant deep/late gain therefore came from nonstationary noise modeling, with additional benefit from axial structure and slice timing.

\subsection{FMD Calibration and Ablation Analysis}

On FMD, PhoST-Field improves average PSNR by 0.67 dB over SINF (\tabref{tab:fmd}). Because FMD is static and 2D, this isolates calibration and guarded cross-fitting from native 4D representation. On fixed data, changing continuous $x$--$y$--$t$ to $x$--$y$--$z$--$t$ raised PSNR from 30.87 to 32.18 dB and SSIM from 0.909 to 0.928, while NRMSE fell from 0.096 to 0.082 (\tabref{tab:fixed}). Location-dependent NLL added 1.79 dB in deep/late regions (\tabref{tab:strata}), separating representation from noise-model gains.

Dose constraints reduced bleaching-field error from 14.2\% to 5.4\% and false correction from 8.3\% to 2.8\%. Event protection reduced biological-trend error from 16.4\% to 7.1\% and false correction from 22.1\% to 6.9\%. Against random masking, guarded four-fold fitting reduced NLL from 1.74 to 1.58, residual correlation from 0.129 to 0.026, and false structure from 8.7\% to 1.2\%. Removing the guard raised correlation to 0.081 and false structure to 4.9\%, showing that fold exclusion requires correlated-neighborhood isolation.

Increasing $K$ from three to four raised PSNR from 31.96 to 32.18 dB and reduced correlation from 0.033 to 0.026. Six folds reached 32.26 dB but increased cost from $4.0\times$ to $6.0\times$; four folds balanced quality, leakage control, and computation.

\subsection{Downstream Evaluation on Live Data}

\begin{table}[tb]
\centering
\caption{Downstream evaluation on live CTC 3D+t data.}
\label{tab:ctc}
\compacttablestyle
\scriptsize
\setlength{\tabcolsep}{2.4pt}
\resizebox{0.35\textwidth}{!}{%
\begin{tabular}{llrrr}
& & \multicolumn{3}{c}{Structure and Tracking} \\
\cmidrule(lr){3-5}
Method & Venue & Seg. F1 $\uparrow$ & Track err. $\downarrow$ & Vol. bias $\downarrow$ \\
\midrule
\rowcolor{tableStripe}
Raw & -- & .681 & 6.42 & 18.7 \\
DeepCAD-RT & NB'23 & .748 & 5.31 & 14.2 \\
\rowcolor{tableStripe}
SRDTrans & NCS'23 & .774 & 4.76 & 11.8 \\
TeD & PhotoniX'25 & .792 & 4.39 & 10.6 \\
\rowcolor{tableStripe}
FAST & NC'25 & .785 & 4.52 & 11.1 \\
SINF & TPAMI'26 & .806 & 4.08 & 9.4 \\
\rowcolor{tableHighlight}
\textbf{PhoST-Field} & \textbf{Ours} & \textbf{.838} & \textbf{3.37} & \textbf{6.8} \\
\bottomrule[0.8pt]
\end{tabular}
}
\end{table}

Across both CTC datasets, PhoST-Field achieved 0.838 segmentation F1 and reduced tracking error from $6.42$ to $3.37\,\mu\mathrm{m}$ (\tabref{tab:ctc}). Against SINF, F1 increased by 0.032, tracking error fell 17.4\%, and volume bias fell 2.6 points. Event recall increased from 0.804 to 0.846 as false-event rate decreased from 0.094 to 0.071. Simultaneous improvements in boundaries, tracking, volume, and events extended the benefit beyond single-frame appearance. These metrics support downstream utility but depend on segmentation, tracking, and annotation accuracy and cannot replace voxel-level ground truth.

\subsection{Computational Efficiency}

Each fold has 2.52 million parameters. Four-fold cross-fitting costs about $4\times$ one fold but runs independently in parallel. On a 24-GB RTX 4090, peak use stayed below 16 GB; a 50-time-point sample trained in 24 minutes and inferred in under 2 minutes, permitting consumer-GPU deployment.

\FloatBarrier

\section{Discussion}

The results suggest that denoising sequentially scanned, photon-limited 3D+t data requires consistency among acquisition time, spatially varying noise, and image formation. The continuous field retains inter-slice sampling, physical constraints distinguish attenuation from biological dynamics, and guarded cross-fitting enforces spatial and temporal separation. Together, these components address structural information, statistical calibration, and leakage. However, observation-domain denoising cannot uniquely separate slow global biological changes from photobleaching without an external anchor. Outputs therefore represent a constrained relative correction, not an unconditional reconstruction of unbleached ground truth. Reference channels, fluorescent beads, or fixed specimens could strengthen identifiability.

\section{Limitations}

Strict cross-fitting requires multiple fold models, increasing computation despite independent execution; four folds provide a practical quality--efficiency trade-off. The Poisson--Gaussian likelihood models major photon-limited noise sources but not strong sCMOS row noise, saturation, compression, or device preprocessing, which require additional calibration. Semi-synthetic benchmarks cover only predefined degradations. Spatially varying PSFs, long-range scan correlations, complex backgrounds, nonexponential bleaching, and metadata errors remain potential mismatch sources. Bleaching decomposition depends on cumulative dose and low-capacity priors, especially when global changes lack anchors. Because live data rarely provide clean voxel-level targets, validation combines semi-synthetic tests, fixed-specimen references, paired low-/high-dose data, and downstream tasks. Stronger pixel-level transfer claims require broader paired datasets and quality control.

\section{Conclusion}

PhoST-Field provides self-supervised continuous restoration for sequentially scanned, photon-limited 3D+t fluorescence data. It combines actual slice timestamps, a calibrated nonstationary Poisson--Gaussian likelihood, strict out-of-fold prediction, and dose-aware bleaching constraints. Evaluations on fixed samples, FMD, and live CTC data show improved restoration and calibration in deep, late, and low-count conditions across varying depths and durations. The resulting images support more reliable segmentation, tracking, and event analysis in long-term microscopy.

\section*{Acknowledgments}

This work is supported by Hong Kong Research Grants Council (Project 11201825), and City University of Hong Kong (Projects 7030041 and 9610460) to Hong Yan.

\bibliography{phost_field_refs}
\end{document}